\documentclass[letterpaper,journal]{IEEEtran}
\usepackage[T1]{fontenc}
\usepackage{amsmath,amssymb}
\usepackage{booktabs,tabularx,pict2e}
\usepackage[nocompress]{cite}
\usepackage{flushend}
\usepackage[hidelinks]{hyperref}

\hypersetup{
  pdftitle={Deterministic Gossiping and Sparse Reporting in Directed Radio Networks},
  pdfauthor={Qin Xin},
  pdfsubject={Distributed algorithms for unknown directed radio networks}
}
\newtheorem{theorem}{Theorem}
\newtheorem{lemma}[theorem]{Lemma}
\newtheorem{proposition}[theorem]{Proposition}
\newtheorem{corollary}[theorem]{Corollary}
\newcommand{\Ot}{\widetilde O}
\newcommand{\In}{N^{-}}
\newcommand{\card}[1]{\lvert #1\rvert}
\newcommand{\ceil}[1]{\left\lceil #1\right\rceil}
\newcommand{\floor}[1]{\left\lfloor #1\right\rfloor}
\newcommand{\NN}{\mathcal N}
\allowdisplaybreaks[1]

\begin{document}

\title{Deterministic Gossiping and Sparse Reporting\\in Directed Radio Networks}
\author{Qin~Xin%
\thanks{Q. Xin is with the Faculty of Science and Technology, University of the Faroe Islands, T\'orshavn, Faroe Islands (e-mail: qinx@setur.fo).}}
\markboth{Manuscript for IEEE Transactions on Parallel and Distributed Systems}
  {Xin: Deterministic Gossiping and Sparse Reporting in Directed Radio Networks}

\maketitle
\begin{abstract}
We study deterministic gossiping with unrestricted packets in strongly connected directed radio networks with unknown topology and no collision detection. For polynomially bounded identifiers, our protocol bounds the round count by the smaller of the four-thirds power of the station count and the three-fifths power of the product of the station and arc counts, up to polylogarithmic factors. It achieves this bound without knowing the arc count. Replaying transmission decisions lets receivers publish acknowledgments in parallel and eliminates a scan of the identifier range. In linearly sparse networks the resulting exponent is six-fifths. We also give a deterministic protocol that publishes one genuine witness per distinct key even when several stations propose the same key. When the key count lies between one and the station count, the round bound is the station count times the square root of the key count, up to polylogarithmic factors. The key count may be unknown. Routes recovered from marked stations' reports certify a gathering tree. Gossiping can then adapt between learning incoming layers and delivering the records of stations still outside the tree.
\end{abstract}
\begin{IEEEkeywords}
Deterministic distributed algorithms, gossiping, multi-broadcast, radio networks, selective families.
\end{IEEEkeywords}

\section{Introduction}
\label{sec:intro}
\IEEEPARstart{A}{ successful} radio reception reveals a directed arc to the receiver. The transmitter may have no reverse link, and the same null observation arises from silence and a collision. These constraints make it difficult to turn a local reception into coordinated progress. We consider \emph{gossiping}, in which each of \(n\) stations starts with one record and must obtain all \(n\) records. The topology is a fixed, strongly connected digraph with \(m\) arcs. Station identifiers are distinct and lie in \([N]\), where \(N\) is polynomial in \(n\). Packets may carry an entire inventory.

G\k{a}sieniec, Radzik, and Xin~\cite{grx} gave an \(\Ot(n^{4/3})\)-round deterministic gossiping algorithm for polynomial identifiers. Wu and Chrobak~\cite{wu} obtained \(\Ot((mn)^{3/5})\) rounds for linear identifiers and asked whether this bound extends to polynomial ranges. The subsequent bound of Xin~\cite{xin} contains an additive \(N\) term in its density-sensitive branch, caused by an identifier scan. Replaying a schedule lets receivers publish which stations reached them and removes the scan.

\subsection{Contributions}
\emph{Density-sensitive gossiping.} We extend the density bound to polynomial identifiers in \(\Ot(\min\{n^{4/3},(mn)^{3/5}\})\) rounds, with \(m\) unknown (Theorem~\ref{thm:density}). Given a recorded schedule that disseminates records from a set of receivers \(H\), we let those receivers listen to a probe and then publish their receipt lists by replay. All stations can retire the reported transmitters before a later probe. The same sequence of transmissions certifies a schedule for \(H\) and its incoming neighbors. We combine this feedback with a degree-banded protocol. Its main invariant is that each target record either reaches a certified relay or reaches a receiver whose inventory can be published. If \(m=\Theta(n)\), the bound is \(\Ot(n^{6/5})\).

\emph{Sparse reporting.} A station may propose several keys, each with a witness. We show how to publish one genuine witness per distinct key in \(\Ot(n\sqrt{\max\{1,q\}})\) rounds, where \(q\le n\) is the number of distinct keys (Theorem~\ref{thm:sparse}). The protocol learns neither the identities of the proposers nor \(q\) in advance. It spreads many keys to multiple holders before electing inventories to publish. Counting station--key pairs gives progress even if many stations propose the same key. This yields deterministic multi-broadcast as a special case and supports batched maximum-score queries (Corollary~\ref{cor:elections}).

\emph{Gossiping through marked receivers.} If each station knows whether it belongs to a marked set \(H\), reports from \(H\) can reveal paths directed toward an elected station \(z\). Their union certifies a gathering tree whose vertices may include unmarked relays. Let \(b_j\) count the stations outside this tree after \(j\) incoming layers have been added. Theorem~\ref{thm:coverage} achieves
\begin{equation}
\label{eq:intro-coverage}
\Ot\!\left(\min_{j\ge0}
  \{n(1+\sqrt{\card H}+j)+f(b_j)\}\right),
\end{equation}
where \(f(b)=\min\{b^2,(nb)^{2/3}\}\). The stopping rule uses the observed tree size. For example, if every unmarked station has an arc into \(H\), one expansion suffices. On a directed cycle a single report can reveal a spanning path. Section~\ref{subsec:separation} gives graph families on which the density and coverage bounds differ in opposite directions.

\begin{table*}[!t]
\caption{Deterministic Communication with Unknown Topology}
\label{tab:comparison}
\centering
\renewcommand{\arraystretch}{1.15}
\begin{tabularx}{\textwidth}{@{}Xll@{}}
\toprule
Task and assumptions & Round bound & Source \\
\midrule
Gossiping, polynomial identifiers & \(\Ot(n^{4/3})\) & G\k{a}sieniec, Radzik, and Xin~\cite{grx} \\
Density-sensitive gossiping, linear identifiers & \(\Ot((mn)^{3/5})\) & Wu and Chrobak~\cite{wu} \\
Density-sensitive gossiping, polynomial identifiers in \([N]\) &
\(\Ot(\min\{n^{4/3},N+(mn)^{3/5}\})\) & Xin~\cite{xin} \\
Density-sensitive gossiping, polynomial identifiers, unknown \(m\) &
\(\Ot(\min\{n^{4/3},(mn)^{3/5}\})\) & Theorem~\ref{thm:density} \\
Multi-broadcast, known number of sources \(q\ge1\), private source identities &
\(\Ot(nq)\) & Kuschner~\cite{kuschner} \\
Reporting \(q\ge1\) distinct keys, unknown \(q\), duplicate proposals allowed &
\(\Ot(n\sqrt q)\) & Theorem~\ref{thm:sparse} \\
One maximum-score witness for each of \(t_+\) nonempty queries &
\(\Ot(n\sqrt{\max\{1,t_+\}})\) & Corollary~\ref{cor:elections} \\
Gossiping from local marks \(H\) whose report paths and referee span the network &
\(\Ot(n(1+\sqrt{\card H}))\) & Theorem~\ref{thm:coverage} \\
\bottomrule
\end{tabularx}
\end{table*}

\subsection{Related Work}
\emph{Gossiping and broadcast with unknown topology.} The degree bands, collection of inventories, and final replay in the density argument build on Wu and Chrobak~\cite{wu}. We use the packet-union and residual-completion techniques of~\cite{xin}, along with the permutation selectors of Kuschner et al.~\cite{permutation}. Our use of replay during the construction makes the feedback from an entire receiver band available without serializing the identifiers. For single-source broadcast and network-wide control, we use the generalized broadcast of Czumaj and Davies~\cite{blind}, which admits arbitrary initial seed sets.

\emph{Multi-broadcast.} Limited broadcasts were used for randomized gossiping by Chrobak, G\k{a}sieniec, and Rytter~\cite{cgr}. For \(q\) sources with private identities, Kuschner~\cite{kuschner} uses source selection, limited broadcasting, and inventory collection to obtain \(\Ot(nq)\) deterministic rounds with known \(q\), and separately studies how to determine \(q\). The reporting protocol below isolates many distinct keys in a single selector, uses short broadcasts to replicate each isolated key, and collects several keys per election when sufficiently many keys remain. Clementi, Monti, and Silvestri~\cite{clementi} analyze distributed broadcast and multi-broadcast in terms of parameters including congestion, eccentricity, and degree.

\emph{Topology information and participant locality.} Known-topology broadcast achieves \(D+O(\log^3 n)\) rounds on undirected graphs of diameter \(D\)~\cite{gpx}, with a subsequent improvement of the additive term to \(O(\log^3 n/\log\log n)\)~\cite{cmx}. A randomized bound of \(D+O(\log^2 n)\) holds with high probability in the faultless mesh setting of~\cite{xinxia}. Multipoint-to-multipoint multicast exchanges records among \(k\) participants. Its bounds can depend on the largest distance \(d\) between participants. With known topology and private participant locations, the conference analysis of G\k{a}sieniec et al.~\cite{gkpx} achieves \(O(d\log^2 n+k\log^4 n)\) rounds. For known \(k\), Xin et al.~\cite{xmm} obtain \(O(d\log^2 n+k\log^3 n/\log k)\) on general graphs and \(O(d+k)\) on unit disk graphs. Chlebus, Kowalski, and Radzik~\cite{ckr} obtain \(O(d+k)\) given a topology map and a participant list, including on digraphs. A supplied distance-two coloring using \(c\) colors gives a schedule of length at most \((c-1)d+1\)~\cite{locality}. In our model participant identifiers can serve as keys, giving \(\Ot(n\sqrt{k})\) rounds to deliver the \(k\) records to every station without a topology map or a participant list.

Topology-dependent advice can also encode transmission schedules. Ga\'nczorz, Jurdzi\'nski, and Pelc~\cite{gjp} show that constant-bit advice suffices for deterministic broadcast in \(O(D+\log^2 n)\) rounds on undirected graphs. Krisko and Miller~\cite{km} establish tight advice lengths for multi-broadcast in terms of the number of sources and the maximum degree. With advice of this order, Ga\'nczorz and Jurdzi\'nski~\cite{gj} obtain \(k\)-gathering at a sink in at most \(D+k\) rounds and \(k\)-broadcasting to all stations in \(O(D+k+\log^2 n)\) rounds. Here the identifiers are arbitrary, and topology information is obtained through successful receptions.

\section{Model and Communication Primitives}
\label{sec:model}
Let \(G=(V,E)\) be a fixed simple strongly connected digraph with \(n\ge2\) stations and \(m\) arcs. Each station knows \(n\), the public identifier bound \(n\le N\le n^C\) for fixed \(C\), and its own identifier in \([N]=\{1,\dots,N\}\). An arc \(u\to v\) allows \(v\) to receive from \(u\). In each synchronous round, a station transmits one packet or listens. A listener receives a packet if exactly one in-neighbor transmits. Zero and multiple transmitting in-neighbors give the same null observation. Packets can include the immediate sender's identifier. Packet size, local computation, and memory are unrestricted. We count radio rounds, use \(\ell_N=\ceil{\log_2(2N)}\), and write \(\Ot\) to suppress polylogarithms in \(n\). Constants may depend on the fixed polynomial exponents. The single-station case is local.

Write \(\In(v)\) for the set of in-neighbors, \(d^-(v)=\card{\In(v)}\), and \(\In(H)=\bigcup_{v\in H}\In(v)\). A set is \emph{locally marked} if each station knows its own membership bit. To \emph{publish} a record is to deliver it to every station by the deadline of a common operation. A \emph{ledger} is a public set of credited keys or origin identifiers. A station's inventory also includes records it holds privately or has received outside an election. Only a designated public announcement adds an entry to the ledger. Each original is identified by its owner. Fresh tags have an invocation identifier as part of their type and are created only by their owners. An identifier seen in a control header conveys no origin tag.

\subsection{Generalized Broadcast and Public Elections}
\label{subsec:broadcast}
We use Czumaj and Davies's generalized broadcast with a global clock~\cite[Algorithm~2 and Theorem~23]{blind}. In each invocation, all seeds activate at the common start. A dormant station listens and activates upon receiving the invocation marker. Active stations choose their transmission bits using only their identifiers, first activation times, and the invocation clock. A station activated at the end of a slot may first transmit in the next slot. Auxiliary data may be attached to a marker without affecting these decisions.

For \(1\le k\le n\), use the common, nondecreasing deadline
\begin{equation}
\label{eq:R}
B(k)=c k\ell_N
  \ceil{\log_2\ceil{\log_2(4k)}},\qquad R=B(n).
\end{equation}
The algorithm in~\cite{blind} gives a \emph{single} transmission table that succeeds by \(B(k)\) on every strongly connected instance with at most \(k\) stations and a nonempty seed set, for a large enough absolute constant \(c\). The label range remains \([N]\) even on smaller instances. To specify a finite table, enumerate \(c=1,2,\ldots\) and, for each \(c\), all tables through slot \(B(n)\) in a common order. Test each table on strongly connected labeled graphs with \(j\le n\) stations and all nonempty simultaneous seed sets, using deadline \(B(j)\). The cited guarantee ensures that the search terminates. A shift by one accommodates the source's identifier indexing. Each call starts with its own clock and activation state.

A common OR of local bits takes \(R\) rounds by taking the true stations as seeds and reading the active bit at the deadline. With no seeds, all stations remain dormant. Binary search with OR queries on identifier prefixes elects the minimum-identifier station \(z\) in \(O(R\log(2N))\) rounds. To \emph{elect a witness} for a frozen predicate, let eligible stations seed a broadcast carrying their witnesses. Each newly active station stores a witness from its first invocation reception and forwards it as its activation witness. At deadline \(R\), \(z\) holds an eligible witness if there was a seed, using its own witness when eligible. A separate broadcast from \(z\) publishes the chosen witness or an empty response. The second broadcast distributes the fixed referee decision. A witness election therefore has a public duration of \(2R\).

Several protocols can share the radio by assigning each one a slot per cycle in a common order. A copy executes only in its assigned slots, with a separate clock, state, and tag space. Successful receptions and replay refer to that copy's clock. If each copy has a common completion event, all stations can select the first completed copy at a cycle boundary. With \(p\) copies this takes at most \(p\) times the smallest completion time.

\subsection{Partial Isolation and Reception Guarantees}
\begin{lemma}[Partial isolation]
\label{lem:selectors}
For integers \(k\ge1\) and \(0\le e<k\), there is a public list of
\[
O\!\left(\frac{k^2}{e+1}\log(2N)\right)
\]
subsets of \([N]\) that isolates all but at most \(e\) members of every \(X\subseteq[N]\) of size at most \(k\). A row isolates \(x\in X\) if its intersection with \(X\) is \(\{x\}\).
\end{lemma}
\begin{IEEEproof}
The case \(\card X\le e\) is vacuous, and \(k=1\) needs just the row \([N]\). For \(k\ge2\), form each row by including every label independently with probability \(1/k\). For fixed \(Y\subseteq X\) of size \(e+1\), a row isolates some member of \(Y\) with probability
\[
\frac{e+1}{k}(1-1/k)^{\card X-1}\ge\frac{e+1}{3k}.
\]
The inequality uses \((1-1/k)^{k-1}\ge\exp(-1)\). Encode a pair \((X,Y)\) as an increasing list of the members of \(X\), each with its membership bit in \(Y\), padded to length \(k\) with a blank symbol. There are at most \((2N+1)^k\) pairs. With \(L_N=\ceil{\log_2(2N+1)}\) and \(\ell=\ceil{3k(kL_N+1)/(e+1)}\) independent rows, the probability that any pair fails is at most
\((2N+1)^k\exp(-\ell(e+1)/(3k))\le\exp(-1)<1\).
Here \(L_N\ge\ln(2N+1)\). If more than \(e\) members of a contender set were unisolated, they would contain a failing \(Y\). Choose the first valid list of length \(\ell\) in a common enumeration.
\end{IEEEproof}

For integer \(Q\ge1\), let \(\mathcal L(K,Q)\) concatenate the lists of Lemma~\ref{lem:selectors} at powers of two \(k\) through the first power at least \(K\), with \(e=\floor{k/(4Q)}\). Since \(e+1\ge k/(4Q)\), the length is \(O(KQ\log(2N))\). For a contender set of size \(s\in[1,K]\), its first covering scale satisfies \(k<2s\) and leaves fewer than \(s/(2Q)\) unisolated. In particular, \(\mathcal L(K,1)\) is a \emph{weak} selector of cap \(K\), isolating at least one member of each nonempty contender set of size at most \(K\). Setting \(e=0\) directly in Lemma~\ref{lem:selectors} gives a \emph{strong} selector of length \(O(K^2\log(2N))\).

\begin{lemma}[Reception certificate]
\label{lem:reception}
With a fixed set \(A\) of allowed transmitters, let \(d_A(v)=\card{A\cap\In(v)}\). If \(v\)'s closed contender set \(A\cap(\In(v)\cup\{v\})\) has at most \(K\) members, the schedule \(\mathcal L(K,Q)\), \(Q\ge2\), lets \(v\) receive from at least \((1-1/Q)d_A(v)\) distinct in-neighbors.
\end{lemma}
\begin{IEEEproof}
If \(d_A(v)>0\), the closed set has size \(s\le d_A(v)+1\le2d_A(v)\). It contains fewer than \(s/(2Q)\le d_A(v)/Q\) unisolated members. Each isolated in-neighbor transmits without an interfering in-neighbor, and \(v\) listens because its own identifier is excluded if \(v\in A\). For \(d_A(v)=0\) there is nothing to show.
\end{IEEEproof}

\begin{lemma}[Packet-union certificate]
\label{lem:union}
Fix an allowed set \(A\). Each station \(u\) freezes a set \(P_u\) of designated records identified in \([N]\). For \(2\le K\le n\) and \(1\le h\le n\), a schedule of \(O(Kh\log^2(2N))\) rounds guarantees, at every receiver \(v\) with at most \(K\) closed contenders, that its final set \(W_v\) of designated records satisfies
\[
P_v\cup\bigcup_{u\in A\cap\In(v)}P_u\ \subseteq W_v
\quad\text{or}\quad \card{W_v}\ge h .
\]
\end{lemma}
\begin{IEEEproof}
For \(h>K\), a strong selector on senders suffices, with cost \(O(K^2\log(2N))\). Suppose \(h\le K\). First use \(\mathcal L(K,\max\{2,h\})\), transmitting even an empty frozen set. By Lemma~\ref{lem:reception}, at most \(\ceil{K/h}\) allowed in-neighbors of \(v\) are unheard. For each row of a strong selector of cap \(h\) on record identifiers, run a weak \emph{sender} selector of cap \(\ceil{K/h}\). An allowed station participates if its frozen set intersects the record row, and it transmits that set whenever selected. Auxiliary records may be appended throughout.

Suppose \(\card{W_v}<h\) and an entry record \(\pi\) in the union is missing. A record row isolates \(\pi\) in \(W_v\cup\{\pi\}\). The receiver's own frozen set and the frozen sets of all neighbors heard in the first stage are subsets of \(W_v\), so none of those stations participates for that row. At least one unheard in-neighbor participates because it carries \(\pi\). A weak selector isolates some participant from this nonempty set of at most \(\ceil{K/h}\) in-neighbors, while \(v\) listens. The isolated sender delivers a record in the row that was outside \(W_v\), a contradiction. The two stages cost \(O(Kh\log(2N))\) and \(O(h^2\ceil{K/h}\log^2(2N))\). The latter is \(O(Kh\log^2(2N))\) because \(h\le K\).
\end{IEEEproof}

\subsection{Recorded Schedules and Temporal Reachability}
\label{subsec:replay}
Each station can record its own transmit/listen bit in every round of an interval \(I\). On replay, a station transmits in every recorded transmit slot, using a marker if it has no data. Let \(E_t\) be the set of arcs on which reception succeeds in slot \(t\) of \(I\). The graph and the transmit/listen decisions determine \(E_t\), so this set also describes slot \(t\) of a replay. A \emph{temporal path} follows successful receptions in strictly increasing slots, with waiting allowed. Let \(R_I(U)\) be the set of vertices temporally reachable from \(U\) in \(I\).

To relate reachability to data, consider a record initially held exactly by \(U\). If each transmission carries the sender's inventory from before the slot, the holders satisfy
\begin{equation}
\label{eq:temporal}
\begin{aligned}
X_0&=U,\\
X_t&=X_{t-1}\cup\{v:\ \exists u\in X_{t-1},\ (u,v)\in E_t\}.
\end{aligned}
\end{equation}
The update also enumerates the vertices reachable from \(U\) by slot \(t\). In particular, \(X_{\card I}=R_I(U)\). Every entry record can use this argument independently within the same replay. For consecutive intervals \(I,J\), the reachability from \(U\) through the concatenation is \(R_J(R_I(U))\). Waiting at the boundary allows any holder reached in \(I\) to act as a starting station in \(J\).

A recorded interval \(I\) \emph{certifies} a station \(u\) if \(R_I(\{u\})=V\), and it is a \emph{schedule for \(H\)} if it certifies every \(u\in H\). A tag held only by \(u\) at entry proves certification if it becomes global, meaning that every station holds it. Each copy must trace back to \(u\) along successful receptions. A record is \emph{quasi-disseminated relative to \(I\)} if, at the end of \(I\), it is global or held at a station certified by \(I\). By~\eqref{eq:temporal}, replaying \(I\) with the inventories at its end disseminates all such records simultaneously~\cite{wu,xin}.

The start of the interval matters. On the directed cycle \(s\to u\to v\to s\), let \(u,v,s\) transmit in that order, each forwarding its whole inventory. The tag of \(u\) is global after the second slot. A record from \(s\) reaches \(u\) in slot three. Replaying all three slots carries it from \(u\) to \(v\), whereas replaying the last slot alone cannot do so. We use this distinction when completing gossiping from a partial ledger.

\section{Publishing Receiver Acknowledgments by Replay}
\label{sec:feedback}
A probe reveals a successful reception to the receiving station. Replaying a previously recorded schedule publishes the receiver's list of successful transmitters together with the other receivers' lists. Later probes can omit transmitters already named in a public list.

\begin{lemma}[Frontier feedback]
\label{lem:feedback}
Let \(H\) be locally marked. Suppose every station has its own action bits for a length-\(U\) schedule for \(H\), with common interval boundaries. For any integer \(s\ge2\), the stations can publish the frozen inventories at \(H\cup\In(H)\) and identify this set in
\[
sU+O\bigl(sn^{1+1/s}\log(2N)\bigr)
\]
rounds. The resulting interval is a schedule for \(H\cup\In(H)\).
\end{lemma}
\begin{IEEEproof}
Freeze each station's entry inventory and start with every station outside \(H\) eligible. Set \(Q=\max\{2,\ceil{n^{1/s}}\}\). Repeat the following operations \(s\) times.

\emph{Probe.} Run \(\mathcal L(n,Q)\) on the eligible stations. Every \(v\in H\) listens. Each sender includes its identifier and entry inventory. Receiver \(v\) prepares a report containing its own identifier, the list of eligible senders it heard, and the union of its entry inventory and the inventories it received.

\emph{Publish and retire.} Replay the schedule for \(H\), using the reports as entry data. All stations obtain the same reports by the replay deadline. They retire every reported outside sender for all remaining probes. During later replays, retired stations still act according to their saved bits.

If \(d_i(v)\) is the number of eligible in-neighbors of \(v\in H\) after \(i\) probes, Lemma~\ref{lem:reception} gives \(d_{i+1}(v)\le\floor{d_i(v)/Q}\). The inequality holds even if different receivers hear different senders, since retirement uses the union. Consequently \(d_s(v)\le(n-1)/Q^s<1\). Every outside predecessor has thus been reported at least once, and the union of all reported identifiers with \(H\) is precisely \(H\cup\In(H)\). A report identifies its author even if it contains no outside sender. With \(H=\varnothing\), the result is the empty set.

For any \(u\in H\), its entry data follow the temporal paths of a replay from \(u\). For any \(u\in\In(H)\setminus H\), consider the probe in which it first appears in a report. The recorded reception from \(u\) enters \(H\) before the subsequent replay. Appending the receiving station's replay paths gives temporal paths from \(u\) to all stations within the feedback interval. This proves the schedule guarantee. The \(s\) probes and replays give the stated cost.
\end{IEEEproof}

With \(s=5\), the total probe cost is \(\Ot(n^{6/5})\). We use this choice in the density protocol. The following consequence instead trades the number of probes against the number of expansions.

\begin{corollary}[Replay bound for incoming eccentricity]
\label{cor:diameter}
For \(n\ge3\), elect a referee \(z\) by a common rule and let \(r=\max_{u\in V}\operatorname{dist}_G(u,z)\). Without knowing \(r\), gossiping takes
\[
\Ot\!\left(\min_{2\le s\le\ceil{\log_2 n}}
  s^r n^{1+1/s}\right)
\]
rounds. Bounded \(r\) gives \(\Ot(n)\), and \(r=o(\log n)\) gives \(n^{1+o(1)}\).
\end{corollary}
\begin{IEEEproof}
A single-source broadcast gives a schedule of length \(R\) for \(H_0=\{z\}\). Apply Lemma~\ref{lem:feedback} repeatedly to form schedules for \(H_{j+1}=H_j\cup\In(H_j)\). These are the sets of stations at distance at most \(j+1\) to \(z\), and they are public. For fixed \(s\), the schedule lengths obey \(U_{j+1}\le sU_j+O(sn^{1+1/s}\log(2N))\). Summing the geometric series shows that the construction through the first \(H_j=V\), at \(j=r\), and the final replay have total cost \(\Ot(s^rn^{1+1/s})\), including electing \(z\). Interleave the \(O(\log n)\) choices of \(s\) and stop at the first common finish. For bounded \(r\), choose \(s=\ceil{\log_2 n}\). For \(r=o(\log n)\) and \(r\ge1\), take \(s\) of order \((\log n)/r\) in the allowed range. The logarithm of the overhead beyond \(n\) is \(O(r[1+\log((\log n)/r)]+\log\log n)=o(\log n)\).
\end{IEEEproof}

\section{Density-Sensitive Gossiping}
\label{sec:density}
\begin{theorem}[Density-sensitive gossiping]
\label{thm:density}
On every strongly connected directed radio network with \(n\) stations, \(m\) arcs, and \(N\le n^C\), deterministic gossiping takes
\begin{equation}
\label{eq:density}
\Ot\!\left(\min\{n^{4/3},(mn)^{3/5}\}\right)
\end{equation}
rounds. The only common graph parameters supplied to the protocol are \(n\) and \(N\).
\end{theorem}

The protocol tries public arc budgets \(M\) up to \(\ceil{n^{11/9}}\), the crossover between the two terms in~\eqref{eq:density}. Table~\ref{tab:trial} summarizes a trial. The trial constructs a schedule for successively larger target sets. Its duration is public for every guess, while its delivery guarantee requires \(m\le M\). A separate network-wide test certifies completion.

\begin{table}[!t]
\caption{Schedule Construction in an Arc-Budget Trial}
\label{tab:trial}
\centering
\renewcommand{\arraystretch}{1.18}
\begin{tabularx}{\columnwidth}{@{}lX@{}}
\toprule
Stage & Operation \\
\midrule
Classify & Probe once to estimate in-degrees and assign each receiver to its public interval. \\
Initialize & Record the padded top-set elections as the schedule for the top receivers. \\
Incorporate & For each high band in decreasing order, then for all low classes together, record the frames and the feedback using the old schedule. Replay the full recorded phase and retain the combined interval as the new schedule. \\
Deliver & Replay the last schedule with the original records. Use a common OR to detect a missing original anywhere in the network. \\
\bottomrule
\end{tabularx}
\end{table}

\subsection{Arc Budgets and Degree Bands}
\label{subsec:trials}
For \(n\ge32\), fix \(n\le M\le\ceil{n^{11/9}}\), and write
\[
x=(nM)^{1/5},\qquad Y=x^3,\qquad \eta=n/x^2 .
\]
Here \(x>2\), \(\eta>1\), \(x\le 2^{1/5}n^{4/9}\), and \(Y\ge n^{6/5}\). One run of \(\mathcal L(n,2)\) with all stations eligible lets \(v\) count \(b_v\) distinct in-neighbors heard. With \(\widehat d_v=2b_v\), Lemma~\ref{lem:reception} gives
\begin{equation}
\label{eq:deg-estimate}
d^-(v)\le\widehat d_v\le2d^-(v),\qquad
\sum_{v\in V}\widehat d_v\le 2m.
\end{equation}
Thus each station can determine its class locally. A class with lower degree-estimate cutoff \(d\) has at most \(2M/d\) members when \(M\ge m\). For an ordinary class \(j\) write \(k_j\) for its upper cutoff, \(w_j\) for its public population bound under a sufficient guess, and \(t_j\) for the number of uncredited tags required to qualify an inventory in that class. A receiver with \(\widehat d_v<k_j\) has at most \(K_j=\min\{n,\ceil{k_j}+1\}\) closed contenders.

\emph{Low classes.} Partition \(\widehat d_v<2x\) into dyadic intervals \([k_j/2,k_j)\) with \(k_j=2,4,8,\ldots\), stopping at the first upper cutoff at least \(2x\). Truncate the last interval at \(2x\) and keep its original \(k_j\) in the public parameters. Set \(w_j=\min\{n,\ceil{4M/k_j}\}\) and \(t_j=\ceil{\sqrt{nM/k_j^3}}\). A padded strong selector of cap \(K_j\) has period \(p_j=O(k_j^2\ell_N)\). Since \(k_j=O(x)\),
\begin{equation}
\label{eq:low}
p_j=O(n\ell_N),\quad t_jp_j=O(Y\ell_N),\quad nw_j/t_j=O(Y).
\end{equation}
Indeed \(t_j k_j^2\le\sqrt{nM k_j}+k_j^2\) and \(nw_j/t_j\le4\sqrt{nM k_j}+n/t_j\). The threshold is obtained by balancing the path cost \(t_j k_j^2\) with the election cost \(n(M/k_j)/t_j\). A threshold exceeding the class size simply cannot qualify an inventory in that class.

\emph{High bands.} Starting at \(d=2x\), form consecutive bands \([d,k)\) by setting
\[
\begin{aligned}
k&=\min\{x^2,d^2/x,\eta d\},\\
t&=\ceil{x^2/d},\qquad w=\min\{n,\ceil{2M/d}\}.
\end{aligned}
\]
Advance \(d\) to \(k\) and stop at \(x^2\). The thresholds are nonincreasing with \(d\). The bounds used for an individual band are
\begin{equation}
\label{eq:high}
kt^2=O(Y),\qquad kt=O(n),\qquad nw/t=O(Y).
\end{equation}
For the first two, use \(t\le2x^2/d\) and the cutoffs \(k\le d^2/x\) and \(k\le\eta d\), respectively. For the third, \(t\ge x^2/d\) gives \(nw/t\le 2nM/x^2+n/t=O(Y)\).

The normalized cutoff \(\rho=d/x\) starts at \(2\) and changes to \(\min\{x,\rho^2,\eta\rho\}\). While \(\rho<\eta\), the update is a squaring capped at \(x\), allowing at most \(\ceil{\log_2\log_2 x}\) steps. Once \(\rho\ge\eta\), the update multiplies by \(\eta\) and caps at \(x\). At most \(\ceil{\log_\eta x}=O(1)\) such steps suffice, since \(\eta\ge 2^{-2/5}n^{1/9}\). The number of high bands is thus at most \(\ceil{\log_2\log_2 x}+O(1)\).

Exact endpoints can be computed without real arithmetic. With \(\xi=nM\), store \(D_5=d^5\), initially \(32\xi\), and compute \(K_5=\min\{\xi^2,D_5^2/\xi,n^5 D_5/\xi^2\}\). Test high-band membership by \(D_5\le\widehat d_v^5<K_5\). The cap is obtained from the least integer whose fifth power is at least \(K_5\). The threshold \(t\) is the least integer with \(t^5D_5\ge\xi^2\), and \(\ceil{2M/d}\) is the least integer \(w'\) with \((w')^5D_5\ge(2M)^5\). Then advance by setting \(D_5=K_5\). For a low class, \(t_j\) is the least integer with \(t_j^2k_j^3\ge\xi\). These comparisons, together with testing \(\widehat d_v^5\ge\xi^2\) for the top class, fix the interpretation of every cutoff, including equality.

\emph{Top receivers.} The stations with \(\widehat d_v\ge x^2\) form the top set. Give them fresh owner tags and elect a common referee. In each of \(\ceil{2M/x^2}\) witness elections, an unpublished top station may propose its own tag. Run all elections, including padding after an empty response. For \(M\ge m\) there are at most \(2M/x^2\) top stations, so the interval publishes all their tags and certifies a schedule for the top set. Its cost is \(\Ot(n+nM/x^2)=\Ot(Y)\), including referee election. The cutoff \(x^2\) makes this cost comparable to the cost of low classes at \(k_j=\Theta(x)\), since \(nM/x^2=\sqrt{nM x}=x^3\).

\subsection{Frames for Incorporating a Receiver Class}
\label{subsec:core}
Let \(H\) be the union of the top set and the high bands already incorporated, with a recorded schedule of length \(U\). The target \(S\) is the next lower high band, or the union of all low classes in the final phase. Each phase aims to certify a schedule for \(H\cup S\). At entry, every station \(v\) creates a fresh owner tag \(\pi_v\) carrying its identifier and class. Each transmission includes \emph{all} phase tags held by the sender before that physical slot, even during control elections. Every successful receiver retains these tags. Each phase has a fresh common ledger \(F\); a tag is pending until an elected inventory credits it. This distinction keeps local copies available for forwarding while ensuring that a credit can be charged only once.

Each frame has \(W\) logical data slots and one election. Every class outside \(H\) has a channel at a fixed position in a logical slot, even when the class is empty. A logical slot consists of one physical slot per channel, in a fixed common order. The class of a channel determines its reception guarantee. Transmitters on a channel may belong to any class.

\emph{Data slots.} A low channel runs the strong selector of cap \(K_j\). A high channel \(j\) runs Lemma~\ref{lem:union} at cap \(K_j\) with \(h=t_S\), the threshold of the target high band. Its designated records are the pending tags owned by stations in \(S\). During a period the transmit gates use only the designated sets frozen at the period's start, even when receptions on other channels add data. All channels can append newly acquired phase tags to their transmissions.
Since \(t_S\le\ceil{x/2}\le n\), the packet-union lemma applies. Every high band outside \(H\) has \(t_j\ge t_S\), hence its period satisfies \(p_j=O(k_jt_S\ell_N^2)=O(n\ell_N^2)\). Low periods satisfy this bound by~\eqref{eq:low}. Pad all periods to powers of two and take \(W\) to be the least power of two at least \(\max(\{R\}\cup\{p_j\})\). Thus \(p_j\mid W\) for every channel and \(W=O(n\ell_N^2)\). With \(W\ge R\), each frame costs \(O(W\ell_N)\) physical slots, including its election.

\emph{Election.} Freeze all inventories at the data endpoint. A station qualifies if its frozen inventory contains at least \(t_j\) pending tags of some class \(j\) outside \(H\). A \(2R\)-slot witness election publishes one qualifying inventory or an empty response. The ledger credits exactly the tags in that frozen inventory, and any other tags that arrive during the election are retained for later forwarding.

Call a frame \emph{clean} if its election is empty. For a sufficient trial budget, the number of other frames is at most
\begin{equation}
\label{eq:dirty}
C_{\max}=\sum_{j\text{ outside }H}\floor{w_j/t_j}
       =O(Y\ell_N/n).
\end{equation}
To see this, charge each nonempty election to the first class whose threshold is met in the elected inventory. The resulting credits include at least \(t_j\) previously uncredited tags of that class. The ledgers are increasing, so credits used in different frames are disjoint. This bounds the number charged to a class by \(\floor{w_j/t_j}\). Equations~\eqref{eq:low} and~\eqref{eq:high} bound each summand, and there are \(O(\log n)\) classes.

\subsection{Progress Along a Path}
A clean frame delivers pending target tags across each full period of the appropriate channel. A low channel receives from every in-neighbor by strong selection. A high channel must deliver the entire designated entry union: the threshold alternative in Lemma~\ref{lem:union} would give a station at least \(t_S\) pending target tags at the end of that period. Inventories grow and the ledger is fixed during the data portion, so this station would still qualify at the data endpoint. Its existence would contradict an empty election.

For analysis, retain only the logical data slots of clean frames and count them in their original order. Each channel \(j\) still has period boundaries every \(p_j\) counted slots because \(p_j\mid W\). Suppose \(u\) holds a target tag after counted slot \(a\), with \(a=0\) at phase entry. For an arc \(u\to w\) whose receiver is in class \(j\) outside \(H\), use the period starting at boundary \(p_j\ceil{a/p_j}\). It lies within a clean frame and ends by counted slot \(a+2p_j\). The tag persists across the intervening physical slots. If it is still pending at the period's start, \(w\) receives it by the end. A credited tag is already global.

For a directed path \(P\) from the tag's owner, let \(\nu_j(P)\) count the hops ending in class \(j\). If every receiver on \(P\) is outside \(H\) and \(\nu_j(P)\le t_j\) for every class, iterating the period argument delivers the tag by counted time
\begin{equation}
\label{eq:travel}
A_0=2\sum_{j\text{ outside }H}t_jp_j=O(Y\ell_N^3).
\end{equation}
For both types of class, \(t_jp_j=O(Y\ell_N^2)\) by~\eqref{eq:low} and~\eqref{eq:high}. There are \(O(\ell_N)\) terms. Run \(\ceil{A_0/W}+2C_{\max}+3\) frames. If \(M\ge m\), the \(\ceil{A_0/W}\)-th clean frame ends at a boundary \(\tau\), leaving at least \(C_{\max}+3\) frames. The total cost is \(O((A_0+W(C_{\max}+1))\ell_N)=O(Y\ell_N^4)\).

\begin{lemma}[Progress to the receiver frontier]
\label{lem:progress}
In a sufficient trial, at the end of the frames each target tag \(\pi_v\), \(v\in S\), is quasi-disseminated relative to the recorded frames or has a holder in \(H\cup\In(H)\).
\end{lemma}
\begin{IEEEproof}
Suppose neither condition holds at the end for \(\pi_v\). Extending a prefix of the frames preserves holders and already certified stations. Thus neither condition holds at \(\tau\). The holder set is nonempty and proper, so strong connectivity supplies an arc \(u\to w\) from a holder to a nonholder. Trace \(\pi_v\)'s first reception backward from \(u\) to \(v\). The first-reception times decrease strictly, giving a simple path \(P\) in forward order. Every vertex on \(P\) holds \(\pi_v\) by \(\tau\). Each vertex also had its own tag at phase entry, and the recorded transmissions on its suffix of \(P\) forward the full current inventory. Hence \(u\) holds all these owner tags at \(\tau\).

Every vertex on \(P\) is outside \(H\), and \(w\) is outside \(H\) because \(u\notin\In(H)\). If \(P\) followed by \(u\to w\) respected all limits \(\nu_j\le t_j\), the clean-period argument would make \(w\) a holder at \(\tau\). Therefore the extended path has at least \(t_j+1\) hops ending in some class \(j\). At least \(t_j\) of these receivers already lie on \(P\) and have distinct owner tags at \(u\). If any of these tags were credited by the end of the core, its owner would be a holder of \(\pi_v\) with a global tag. This is the quasi-dissemination excluded by hypothesis. Thus the \(t_j\) tags remain pending, so \(u\) qualifies in every frame after \(\tau\). This requires more than \(C_{\max}\) successful elections and contradicts~\eqref{eq:dirty}.
\end{IEEEproof}

\subsection{Schedule Construction and Termination}
\label{subsec:density-end}
Use Lemma~\ref{lem:feedback} with \(s=5\) and the schedule for \(H\) to publish the core endpoint inventories at \(H\cup\In(H)\). This publishes the fresh tags of \(H\) and all target tags reaching the frontier. Let \(D\) be the interval from phase entry through feedback. A target tag already quasi-disseminated in the frames is still quasi-disseminated relative to \(D\). By Lemma~\ref{lem:progress}, a replay of \(D\) with full inventories therefore makes every fresh tag of \(H\cup S\) global. They were held only at their owners at the beginning of \(D\), so the combined interval certifies \(H\cup S\).

Let \(U_i\) be the recorded length after \(i\) incorporations. The top elections and each pair of core and probe blocks cost \(O(Y\ell_N^4)\), since \(Y\ge n^{6/5}\). The remaining cost is five copies of the old schedule in \(D\) and five more in its replay. Thus
\begin{equation}
\label{eq:recurrence}
U_0=O(Y\ell_N^4),\qquad U_{i+1}\le 10U_i+O(Y\ell_N^4).
\end{equation}
Among \(b\le\ceil{\log_2\log_2 x}+O(1)\) incorporations, the final one covers the low classes. Each incorporation consumes \(U_i\) rounds for its new schedule, including its recorded replays. Summing~\eqref{eq:recurrence}, and replaying the last schedule on the originals once more, bounds the cost of a trial by \(O(Y\ell_N^4 10^b)=O(Y\ell_N^{4+\log_2 10})\).

Every trial uses a fixed public number of slots as a function of \(n,N,M\). In particular, the number of top elections, class periods, frame counts, and feedback replays are independent of the number of receptions. The inequalities in~\eqref{eq:low} and~\eqref{eq:high} bound the budget parameters even when \(w_j\) is too small to bound the actual class population. With any \(M\), unsuccessful probes and elections still consume their allotted slots. An undersized guess can fail to certify its target sets, but all transmissions and replays remain defined. Phase tags cannot enter the original-record inventories used for the completion test.

Start with \(M=n\), double after each failed trial, and clip the last guess at \(M_{\max}=\ceil{n^{11/9}}\). At each deadline a fresh OR tests whether any station still lacks an original, by counting distinct original owners. A false OR certifies completion for any guess. If the last trial fails, start a fresh execution of the general protocol of~\cite{grx}, with a public deadline of \(\Ot(n^{4/3})\) rounds. For \(n<32\) use this protocol directly. If \(m\le M_{\max}\), the first sufficient \(M_*\) is at most \(2m\), so the trial costs through \(M_*\), including the OR calls, sum to \(\Ot((nm)^{3/5})\). If \(m>M_{\max}\), the trials sum to \(\Ot((nM_{\max})^{3/5})=\Ot(n^{4/3})\), and the fallback fits the same bound. This proves Theorem~\ref{thm:density}.

\emph{Effect of the identifier range.} Let \(m=\Theta(n^c)\), \(N=\Theta(n^\gamma)\), and \(\alpha=3(1+c)/5\). The earlier general density guarantee in~\cite{xin} has exponent \(\min\{4/3,\max\{\gamma,\alpha\}\}\). Equation~\eqref{eq:density} gives \(\min\{4/3,\alpha\}\), a strict improvement when \(c<11/9\) and \(\gamma>\alpha\). For \(m=\Theta(n)\) and \(\gamma\ge4/3\), the improvement in the exponent is \(4/3-6/5=2/15\). At \(m=\Theta(n^{7/6})\), the new density exponent is \(13/10\).

\section{Sparse Reporting and Batched Elections}
\label{sec:sparse}
An inventory can contain many witnesses to the same key. Progress must instead count distinct keys. Our protocol first spreads selected keys to many stations. The resulting multiplicity forces some station to hold several pending keys whenever sufficiently many remain.

\begin{lemma}[Limited broadcast]
\label{lem:limited}
Run a fresh invocation of the generalized broadcast with a nonempty set of seeds, all holding the same key and each holding a valid witness. By slot \(B(k)\), at least \(k\) stations hold the key and a valid witness, for every \(1\le k\le n\).
\end{lemma}
\begin{IEEEproof}
Let \(X\) be the stations active by \(B(k)\). Suppose \(\card X<k\). There is an arc from \(X\) to some \(w\notin X\). Retain \(X\cup\{w\}\) and its induced arcs. For a chosen seed \(s_0\), add any missing arcs from every other retained station to \(s_0\) and from \(s_0\) to every other seed. Each station in \(X\) is reachable from some seed along its activation history, which lies in \(X\). Hence \(s_0\) reaches all of \(X\) and \(w\), and all retained stations can reach \(s_0\). The augmented graph is strongly connected and has at most \(k\) stations.

Use the same table and clock and the same simultaneous seeds. Through slot \(B(k)\), deleted stations were dormant in the original execution. Every added arc enters an original seed, whose first activation time is fixed. Consequently a dormant retained station sees the same transmitting in-neighbors in both runs if their transmission bits have agreed so far. The activation and transmission histories of all retained stations therefore agree by induction. But on the augmented graph the table activates \(w\) by \(B(\card X+1)\le B(k)\), a contradiction. Each activation carries a valid witness inherited from a seed, proving the claim for possession of records.
\end{IEEEproof}

\begin{theorem}[Sparse reporting]
\label{thm:sparse}
Stations have private, fixed proposals from a publicly indexed key universe of polynomial size. Each proposal supplies a key and a genuine witness. If \(q\le n\) distinct keys are proposed, there is a deterministic protocol that publishes all \(q\) keys and one genuine witness per key in
\[
\Ot(n\sqrt{\max\{1,q\}})
\]
rounds. Several stations may propose the same key. The protocol needs neither a source list nor the value of \(q\), and has a common finish.
\end{theorem}
\begin{IEEEproof}
Take a public power of two \(s\) as a bound on pending keys at phase entry. A key is pending if some station proposed it and it is absent from the common ledger. The phase begins with a spreading stage and then publishes inventories. Both stages have bounded duration even if \(s\) is too small.

\emph{Spreading.} Apply Lemma~\ref{lem:selectors} to the key universe with \(k=s\) and \(e=\floor{s/4}\). There are \(O(s\log(2n))\) rows. Put \(k_{\mathrm{b}}=\ceil{n/\sqrt{s}}\), the number of holders sought per isolated key. In each row, start a fresh invocation for \(B(k_{\mathrm{b}})\) slots. A station is a seed if one of its own pending proposals matches the row. It attaches one matching proposal, choosing the smallest matching key and breaking any local ties deterministically. Stations retain received data across rows and reset activation in each invocation. The ledger remains fixed during spreading.

When a row isolates a pending key, all its seeds attach that key, even if their witnesses differ. By Lemma~\ref{lem:limited}, the key then has at least \(k_{\mathrm{b}}\) holders. Therefore, when \(s\) is a valid bound, all but at most \(\floor{s/4}\) pending keys have that many holders in the inventories at the end of spreading. Other rows may also produce genuine copies.

\emph{Publication.} Freeze the inventories and select one genuine witness per key in each, breaking local ties deterministically. Elect a station whose frozen inventory contains at least
\[
g=\max\{1,\ceil{k_{\mathrm{b}}s/(4n)}\}
\]
pending keys. Its witness for the election consists of the frozen records for its pending keys. The announcement credits these keys and fixes their witnesses. Other pending keys in frozen inventories remain eligible in later elections.

Suppose the entry bound \(s\) was valid and more than \(\floor{s/2}\) keys still remain uncredited. More than \(s/4\) of them have at least \(k_{\mathrm{b}}\) holders. Counting station--key pairs therefore gives more than \(k_{\mathrm{b}}s/4\) pairs in the frozen inventories, so some station meets the integer threshold \(g\). An empty response thus certifies at most \(\floor{s/2}\) pending keys. Also stop after \(L=\ceil{4n/k_{\mathrm{b}}}\) successful elections. Each credits at least \(g\) new keys and \(Lg\ge s\), so reaching the cap exhausts all pending keys if \(s\) was valid. With either exit, an entry bound of \(s\) becomes an exit bound of \(\floor{s/2}\).

For the round count, let \(K_{\rm key}\) be the size of the key universe and set
\[
 \ell=\ceil{\log_2(2\max\{N,K_{\rm key}\})},\qquad
 \lambda=\ceil{\log_2\ceil{\log_2(4n)}} .
\]
The \(O(s\ell)\) spreading rows cost \(O(sk_{\mathrm{b}}\ell^2\lambda)\) rounds. At most \(L\) successes and one empty election cost \(O(n^2\ell\lambda/k_{\mathrm{b}})\). For \(1\le s\le2n\), \(sk_{\mathrm{b}}\le n\sqrt{s}+s=O(n\sqrt{s})\) and \(n^2/k_{\mathrm{b}}\le n\sqrt{s}\). Thus each phase costs \(O(n\sqrt{s}\,\ell^2\lambda)\) even when \(s\) is too small. The balance uses a short broadcast for each row and allows each elected inventory to credit on the order of \(\sqrt{s}\) keys when \(s\) is large, since \(g\ge\sqrt{s}/4\).

\emph{Unknown number of keys.} An initial OR of proposal presence handles \(q=0\). Otherwise elect the referee and try initial bounds \(1,2,4,\ldots\) through the first power of two at least \(n\). For each initial bound, run phases at descending powers of two down to \(1\), keeping the common ledger across guesses. At the end of a guess, an OR asks whether any original proposer has a key absent from the ledger. A false result certifies completion because every missing key would be detected by one of its proposers.

A guess of at least \(q\) is valid, and successive halvings publish all remaining keys. Within a guess \(s=2^u\), the factor from summing the phases is \(\sum_{i=0}^u 2^{i/2}=O(\sqrt{s})\). The same geometric bound applies across the initial guesses. The first sufficient guess is at most \(2q\), giving \(O(n\sqrt q\,\ell^2\lambda)\) rounds including referee election and the completion tests. The \(q=0\) call uses only the initial OR. Every published witness derives from a proposal, so failed guesses preserve the validity of the ledger and may reduce the work in subsequent guesses.
\end{IEEEproof}

When each marked station proposes its own identifier and record, the theorem delivers all marked stations' records to every station. Moreover, for \(q\ge1\), interleaving with Theorem~\ref{thm:density} gives
\begin{equation}
\label{eq:race}
\Ot\!\left(\min\{n^{4/3},(mn)^{3/5},n\sqrt q\}\right).
\end{equation}
In the gossiping copy each station's original is its entire proposal set. Upon gossiping completion all stations can choose the same witness for each key by a public order. The reporting copy can instead finish with the witnesses fixed by its ledger. The common finish identifies which output to use.

\begin{figure}[!t]
\centering
\setlength{\unitlength}{0.96pt}
\begin{picture}(236,158)
\thinlines
\put(28,20){\framebox(180,120){}}
\put(28,68){\line(5,4){40}}
\put(68,100){\line(1,0){140}}
\put(68,100){\line(0,1){40}}
\put(68,100){\circle*{3}}
\put(5,140){\makebox(18,0)[r]{\scriptsize \(1\)}}
\put(0,100){\makebox(23,0)[r]{\scriptsize \(2/3\)}}
\put(0,68){\makebox(23,0)[r]{\scriptsize \(2/5\)}}
\put(8,20){\makebox(15,0)[r]{\scriptsize \(0\)}}
\put(23,8){\makebox(10,0){\scriptsize \(1\)}}
\put(54,8){\makebox(28,0){\scriptsize \(11/9\)}}
\put(203,8){\makebox(10,0){\scriptsize \(2\)}}
\put(25,152){\makebox(0,0)[l]{\scriptsize Key exponent \(\delta\)}}
\put(216,19){\makebox(0,0)[l]{\scriptsize \(c\)}}
\put(30,118){\makebox(35,0){\scriptsize Density}}
\put(83,118){\makebox(107,0){\scriptsize General gossiping}}
\put(65,49){\makebox(113,0){\scriptsize Sparse reporting}}
\end{picture}
\caption{Smallest upper-bound exponent in~\eqref{eq:race} as a function of arc exponent \(c\) and key exponent \(\delta\). The sloping boundary is \(\delta=(6c-4)/5\). Adjacent regimes give equal exponents along their shared boundary.}
\label{fig:regimes}
\end{figure}
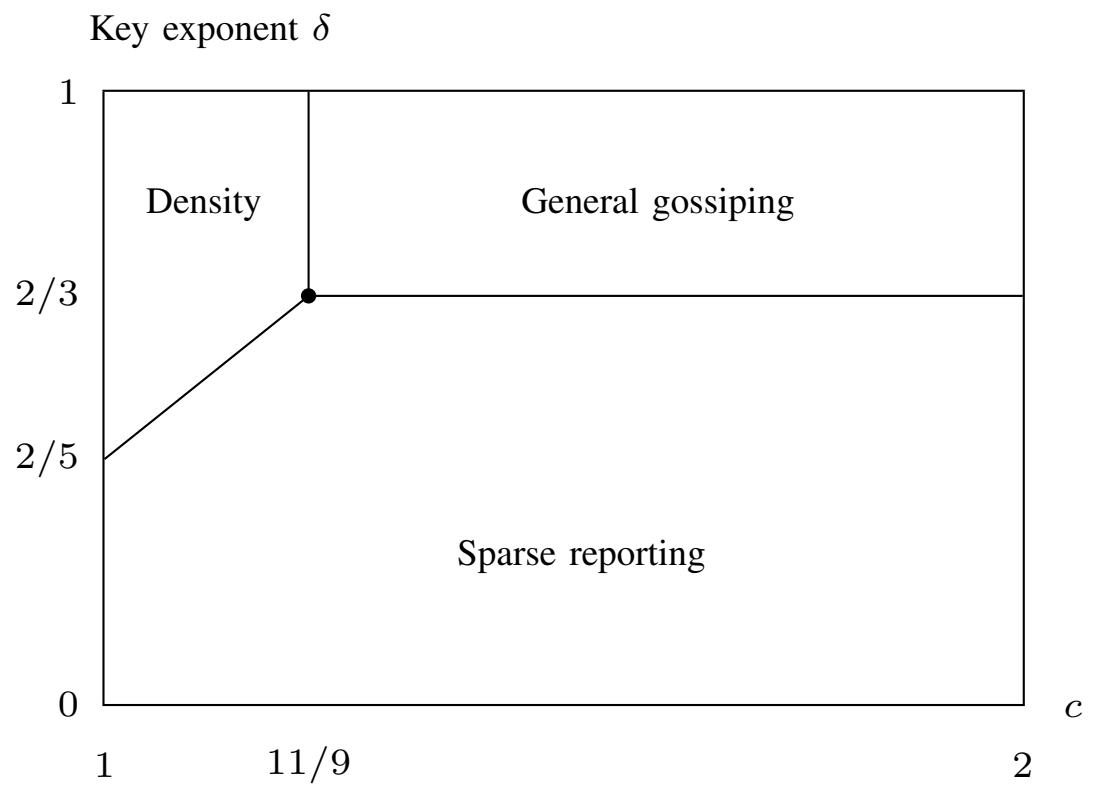

For \(m=\Theta(n^c)\) and \(q=\Theta(n^\delta)\), \(1\le c\le2\), \(0\le\delta\le1\), the three upper-bound exponents are \(4/3\), \(3(1+c)/5\), and \(1+\delta/2\), respectively. Reporting gives the smallest exponent when \(\delta\le\min\{2/3,(6c-4)/5\}\). The three exponents coincide at \((c,\delta)=(11/9,2/3)\), as shown in Fig.~\ref{fig:regimes}.

\subsection{Batched Maximum-Score Queries}
\begin{corollary}[Batched elections]
\label{cor:elections}
Let a polynomial-size universe of query identifiers be public. For each query, a station may supply a private score and a witness, or abstain. Scores have a public binary encoding of fixed length \(O(\log n)\) that preserves their order lexicographically. If \(t_+\le n\) queries have candidates, one maximum-score witness per nonempty query can be published in \(\Ot(n\sqrt{\max\{1,t_+\}})\) rounds without knowing \(t_+\).
\end{corollary}
\begin{IEEEproof}
Freeze the candidates and apply Theorem~\ref{thm:sparse} with query identifiers as keys to find the nonempty queries. If there are none, stop. For each nonempty query maintain a common prefix, initially empty. Start every reporting call with a fresh ledger. A station proposes the query identifier if its candidate's score extends the current prefix with a one. Append one for the identifiers returned and zero for the rest. Conditional on the current prefix matching the maximum, some candidate with that prefix has next bit one exactly when the maximum does. Induction determines all maximum scores. A final call restricts the candidates to those attaining the maximum, so the announced witnesses are valid even with ties. There are \(O(\log n)\) calls, each with at most \(t_+\) distinct keys.

Bounded-length lexicographic codes can be made fixed-width by replacing bits zero and one by \(01\) and \(10\), respectively, and padding with \(00\) pairs. For signed integers with \(O(\log n)\)-bit magnitudes, use sign bit zero for negative scores and one otherwise, then append the padded magnitude, complemented for negative scores. A common width can be found by doubling it and testing for overflow with OR queries. The \(O(\log\log(4n))\) tests fit the bound.
\end{IEEEproof}

\section{Certified Gathering Through Marked Receivers}
\label{sec:coverage}
A marked report can reveal a gathering path to the referee, including unmarked stations on that path. After discovering such paths, the stations can either learn another incoming layer of the tree or finish using the remaining owners. We first bound the cost of the latter operation.

\subsection{Completion from a Common Ledger}
\label{subsec:paths}
A cap-\(k\) \emph{permutation selector} is a list of subsets of \([N]\) such that for each set \(X\) of at most \(k\) identifiers and each ordering of \(X\), some increasing sequence of rows isolates its members in that order. The version for size exactly \(k\) also serves smaller sets by padding and extending their ordering. We use the length \(O(k^2\log(2N))\) of Kuschner et al.~\cite[Theorem~1]{permutation}. The following derivation makes explicit the property needed for the ordered passes.

For \(k=1\), use one full row. For \(2\le k\le N\), independently include each label in each row with probability \(1/k\). Fix an ordered \(k\)-tuple of distinct labels. Scan the rows and advance to the next required label whenever the current row isolates it among the tuple. The probability of advancement conditional on any prior history is \(k^{-1}(1-1/k)^{k-1}\ge 1/(3k)\). Wrap to the first label after completing the tuple so the count over all rows is binomial. With \(48k^2\ell_N\) rows its mean \(\mu\) is at least \(16k\ell_N\ge 2k\). The Chernoff lower-tail bound gives failure probability at most \(\exp(-\mu/8)\le(2N)^{-2k}\). A union bound over at most \(N^k\) ordered tuples guarantees a valid list. Choose the first such list in a common enumeration. In an ordered pass eligible stations follow its rows and forward the records held before each slot.

\begin{lemma}[Completion from a published ledger]
\label{lem:residual}
Suppose a recorded prefix of \(T_0\) rounds starts with originals held only by their owners and publishes the originals of a common ledger \(F\). Put \(a=n-\card F\). For \(a>0\), a continuation achieves quasi-dissemination of all originals within
\begin{equation}
\label{eq:residual}
\Ot\!\left(n+\min\{a^2,(na)^{2/3}\}\right)
\end{equation}
additional rounds. The certification interval is the prefix followed by this continuation. Replaying it completes gossiping in a further \(T_0+\Ot(n+\min\{a^2,(na)^{2/3}\})\) rounds. For \(a=0\), the originals are already global.
\end{lemma}
\begin{IEEEproof}
Let \(A\) be the owners still outside the ledger. Only members of \(A\) transmit during probes and ordered passes, and all stations can determine their eligibility. Call a simple path \(P=(v_0,\ldots,v_\ell)\), \(\ell\ge1\), \emph{active} when every sender \(v_0,\ldots,v_{\ell-1}\) lies in \(A\). Its receiver neighborhood is
\[
\NN_A(P)=A\cap\bigcup_{i=1}^{\ell}(\In(v_i)\cup\{v_i\}).
\]
The endpoint may be credited. Including receivers that belong to \(A\) allows an isolation slot to enforce listening as well as to eliminate interference.

\emph{Ordered pass.} Freeze \(A\) during a pass at cap \(k\). For an active path \(P\) with \(\card{\NN_A(P)}\le k\), its endpoint obtains the originals of all owners in \(\NN_A(P)\). An owner on the path uses its suffix. An off-path owner in the neighborhood uses one arc to a receiver on \(P\), then follows the corresponding suffix. The senders along each such route are distinct and lie in \(\NN_A(P)\). The order in which they must transmit extends to an ordering of this whole set. The isolating rows for those senders exclude all eligible interferers along the route. Each intended receiver either is inactive or is in the excluded part of the set. The route's receptions therefore carry the owner's original to the endpoint. An owner already at the endpoint needs no transmission.

A pass at cap \(\card A\) works for all active paths. If \(A\ne V\), every outstanding original can follow a simple path to its first credited owner. If \(A=V\), every original reaches every station. Thus a single pass at the entry cap \(a\) gives a direct \(\Ot(a^2)\) continuation.

\emph{Initial pruning.} To obtain the other bound, fix \(h=\ceil{(na)^{1/3}}\) and put \(k=2h\). Whenever \(\card A\le k\), use a final pass at cap \(\card A\), or finish if \(A=\varnothing\). Otherwise probe with \(\mathcal L(n,2)\) with the current \(A\) transmitting its originals. Elect a receiver that heard at least \(h\) distinct eligible neighbors, publish those originals, and repeat with the reduced \(A\). After an empty election, each station heard at most \(h-1\) eligible in-neighbors. By Lemma~\ref{lem:reception}, it has at most \(2(h-1)\) such neighbors. Each closed active neighborhood of a single receiver thus has size at most \(2h-1\).

\emph{Doubling the path length.} Assume every active path of length at most \(2^i\) has neighborhood size at most \(k\), as holds for \(i=0\) after pruning. Run an ordered pass of cap \(k\) and freeze the resulting inventories. Repeatedly elect an inventory with at least \(h\) uncredited originals and update the public ledger. Let \(A'\) be the outstanding owners after an empty election. Each \(A'\)-active subpath \(P\) of length at most \(2^i\) was \(A\)-active during the pass. Its endpoint learned all the originals in \(\NN_A(P)\). All frozen inventories now have fewer than \(h\) uncredited originals, so
\[
\card{\NN_{A'}(P)}
=\card{A'\cap\NN_A(P)}\le h-1 .
\]
A path of length at most \(2^{i+1}\) splits into at most two such subpaths. Their receiver neighborhoods union to the path's neighborhood, of size at most \(2(h-1)\le k\). After at most \(\ceil{\log_2(n-1)}\) steps, all active simple paths are covered. A final ordered pass at cap \(k\) gives quasi-dissemination by following paths to first credited owners, or to all destinations if there are no credited owners.

\emph{Cost and final replay.} Each success credits at least \(h\) previously uncredited owners, so at most \(\floor{a/h}\) elections succeed over pruning and doubling. The remaining elections and ordered passes number \(O(\log(2n))\). Probes and elections each cost \(\Ot(n)\), and passes cost \(\Ot(h^2)\) each, including the small-\(A\) exit. Every invoked cap is at most \(n\). The cost is \(\Ot(n+na/h+h^2)=\Ot(n+(na)^{2/3})\). Use the direct pass when \(a^2\le n\), equivalently \(a^2\le(na)^{2/3}\) for \(a>0\). The full recording certifies each credited owner via the dissemination of its original. Thus an original at a credited owner is quasi-disseminated relative to this recording. The replay includes the prefix, which supplies the paths for \(F\). This adapts the path-doubling method of~\cite{grx,permutation,xin} to a bound in the number of outstanding owners.
\end{IEEEproof}

\subsection{Constructing and Expanding a Gathering Tree}
\begin{theorem}[Receiver coverage]
\label{thm:coverage}
Let \(H\) be locally marked and \(z\) be the elected referee. Let \(S_0\) consist of \(z\) and the vertices on one recovered report path from each mark to \(z\). Put \(S_{j+1}=S_j\cup\In(S_j)\), \(b_j=n-\card{S_j}\), and \(f(b)=\min\{b^2,(nb)^{2/3}\}\). There is a deterministic gossiping protocol with round bound
\begin{equation}
\label{eq:coverage}
\Ot\!\left(\min_{j\ge0}\{
 n(1+\sqrt{\card H}+j)+f(b_j)\}\right).
\end{equation}
The bound also holds with \(a_j=n-\card{C_j}\) in place of \(b_j\), where \(C_0=H\cup\{z\}\) and \(C_{j+1}=C_j\cup\In(C_j)\). In particular, \(H\cup\In(H)=V\) implies \(\Ot(n(1+\sqrt{\card H}))\) rounds once the marks are supplied.
\end{theorem}
\begin{IEEEproof}
\emph{Initial tree.} Run sparse reporting with the identifier of each marked station as its key. Only that station originates the report. Give every report copy a route certificate from its owner to its current holder. At the owner the route is empty. Whenever a copy goes from \(u\) to \(v\) in an actual reception, append the arc \(u\to v\) and erase any resulting cycle. Thus a route stored at \(v\) is a simple directed path to \(v\) by induction on receptions. For a report inside an elected inventory, apply this update to that item as the inventory travels to the referee. The report fields and their elections are independent of this route metadata. When a key is first published, \(z\) archives the route of its selected copy, including the length-zero path for its own report.

Every vertex on a route has a directed suffix leading to \(z\). In the union of the recovered paths, let each nonroot vertex choose an outgoing arc that decreases its distance to \(z\), breaking ties by parent identifier. These arcs form a directed tree toward \(z\) spanning exactly \(S_0\). The referee publishes the tree and a postorder. For any later gathering operation, only the station assigned to the current slot transmits. A nonroot transmits once, after its children, and forwards their records with its own. After at most \(n-1\) slots the referee has the entire tree inventory, which it can publish by broadcast. Unmarked vertices on the paths can contribute records in this operation. If \(H\) is empty, the initial tree contains only \(z\).

\emph{One incoming layer.} Keep the public tree on \(S_j\) fixed throughout the probes. Use \(\mathcal L(n,2)\) on eligible outsiders while tree vertices listen. Gather their receipt lists and broadcast them from \(z\), then retire named outsiders for the rest of the layer. After \(t\) probes a tree vertex has at most \(\floor{(n-1)/2^t}\) eligible in-neighbors by Lemma~\ref{lem:reception}. Thus \(\ceil{\log_2 n}\) probes find all outside predecessors. Attach each new vertex as a leaf using its least-identifier reported parent in the old tree. Publish the augmented tree, which spans exactly \(S_{j+1}\), and its postorder. A layer costs \(\Ot(n)\). The initial inclusion \(C_0\subseteq S_0\) is preserved by expansion, so \(b_j\le a_j\), including for hypothetical layers beyond the stopping time.

\emph{Finishing at a given depth.} The discovery stage carries only control data, including the report routes. Each original therefore starts the finish at its owner. If \(b=b_j=0\), gather on the tree and broadcast. If \(0<b\le\sqrt n\), run a permutation selector at cap \(b\) with only the outsiders eligible. Each outsider has a simple path to its first tree vertex with all senders outside the tree. Every eligible in-neighbor and every eligible receiver on that path belongs to the set of \(b\) outsiders. The ordered-pass argument of Lemma~\ref{lem:residual} delivers its original to a tree vertex. Gathering and broadcast then complete gossiping in \(\Ot(n+b^2)\) rounds.

For \(b>\sqrt n\), start recording at the beginning of the gather of the tree vertices' originals. Gather, broadcast, and credit the owners in \(S_j\) by the common deadline. The newly recorded interval is the prefix in Lemma~\ref{lem:residual}, with \(a=b\). Run the continuation and replay that prefix together with the continuation. Recording begins at the gather, so the discovery stage and layer expansions are executed once. The gather, broadcast, continuation, and replay total \(\Ot(n+(nb)^{2/3})\) rounds.

\emph{Stopping without knowing later layers.} Setup costs \(\Ot(n(1+\sqrt{\card H}))\), and each layer makes the current residual \(b_j\) public. Choose a common polylogarithmic factor \(\Lambda\) so one layer costs at most \(L=\Lambda n\) and finishing costs at most \(L+P(b)\), where
\[
 P(b)=\Lambda\min\{b^2,\ceil{(nb)^{2/3}}\}.
\]
After setup, the budget for finishing at depth \(i\) is \(B_i=(i+1)L+P(b_i)\). Stop at the first \(j\) with \(P(b_j)\le(j+1)L\). Cancelling \(\Lambda\) reduces this to an integer comparison. The residual reaches zero in finitely many expansions by strong connectivity.

At the chosen depth \(B_j\le2(j+1)L\). Later budgets are at least \((j+1)L\). If \(i<j\), the failed test at \(j-1\) and monotonicity give \(P(b_i)\ge P(b_{j-1})>jL\), so \(B_i>(j+1)L\). Thus \(B_j\le2\min_{i\ge0} B_i\). Adding setup proves~\eqref{eq:coverage}. Monotonicity of \(f\) gives the bound with \(a_i\ge b_i\). Under \(H\cup\In(H)=V\), \(a_1=0\) yields the stated special case.
\end{IEEEproof}

Let \(\operatorname{dist}_G(v,S_0)=\min_{u\in S_0}\operatorname{dist}_G(v,u)\). The layer recurrence gives \(S_j=\{v:\operatorname{dist}_G(v,S_0)\le j\}\), so \(b_j\) measures the tail of this distance distribution. In particular, if \(j_*\) is the first depth with \(b_{j_*}\le\sqrt n\), then \(P(b_{j_*})\le L\) and the stopping rule accepts by that depth. The round bound is then \(\Ot(n(1+\sqrt{\card H}+j_*))\). The bound accommodates up to \(\sqrt n\) stations at larger incoming distances.

The stopping rule can end discovery even when some tree arcs remain unknown. For example, take \(n=64\), \(H=\varnothing\), and a root \(z\) with 36 stations at incoming distance one, 23 at distance two, and four at distance three. Such a graph is obtained from a gathering tree with these layers by adding arcs from \(z\) to every other station. The residual sizes are \(63,27,4,0\). Dividing the stopping test by \(\Lambda\), the first three residual costs are \(254,144,16\), and the comparison thresholds are \(64,128,192\). The rule stops after two expansions, and the four remaining originals enter the tree by ordered selection. The corresponding budget after setup is \(208\Lambda\), compared with \(256\Lambda\) for learning the third layer and then gathering.

\begin{figure}[!t]
\centering
\setlength{\unitlength}{1pt}
\begin{picture}(220,67)
\linethickness{0.6pt}
\multiput(43,49)(7,0){8}{\line(1,0){4}}
\put(98,49){\vector(1,0){4}}
\put(120,49){\vector(1,0){59}}
\put(188,40){\vector(0,-1){17}}
\put(179,14){\vector(-1,0){60}}
\put(101,14){\vector(-1,0){60}}
\put(32,23){\vector(0,1){17}}
\put(32,49){\circle{18}}\put(32,49){\makebox(0,0){\scriptsize $z$}}
\put(110,49){\circle{16}}\put(110,49){\makebox(0,0){\scriptsize $h$}}
\put(188,49){\circle{16}}\put(188,49){\makebox(0,0){\scriptsize $v_2$}}
\put(188,14){\circle{16}}\put(188,14){\makebox(0,0){\scriptsize $v_3$}}
\put(110,14){\circle{16}}\put(110,14){\makebox(0,0){\scriptsize $v_4$}}
\put(32,14){\circle{16}}\put(32,14){\makebox(0,0){\scriptsize $v_5$}}
\end{picture}
\caption{One report supplies a spanning gathering tree. On this directed cycle the report from the marked station \(h\) reaches the referee \(z\) along all five solid arcs. The dashed arc closes the cycle.}
\label{fig:witness-cycle}
\end{figure}
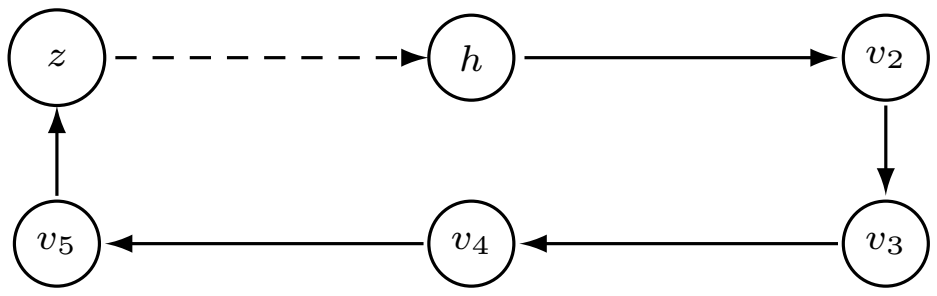

A single path can make \(b_0\) much smaller than \(a_0\). On a directed cycle, mark only the successor \(h\) of the minimum-identifier referee \(z\) (Fig.~\ref{fig:witness-cycle}). The unique simple path from \(h\) to \(z\) traverses every station. Then \(a_0=n-2\) and \(b_0=0\), so gossiping takes \(\Ot(n)\) rounds.

The successor can mark itself when \(z\) transmits alone in one slot. On any digraph this operation marks the out-neighbors of \(z\), giving a choice of marks without a cycle promise.

\begin{corollary}[Gathering by incoming distance]
\label{cor:treeecc}
Let \(z\) be the elected referee and let \(r=\max_{u\in V}\operatorname{dist}_G(u,z)\). Gossiping takes \(\Ot(n(1+r))\) rounds without knowing \(r\).
\end{corollary}
\begin{IEEEproof}
Take \(H=\varnothing\), so \(S_0=C_0=\{z\}\) and \(S_j=C_j\) consists of the stations at directed distance at most \(j\) to \(z\). At \(j=r\), \(b_j=0\), and~\eqref{eq:coverage} gives the result. For every \(s\) in Corollary~\ref{cor:diameter}, \(1+r\le s^r n^{1/s}\), so this bound is also at most the corresponding replay bound up to polylogarithmic factors.
\end{IEEEproof}

\subsection{Generating Marks on an Unknown Graph}
Run \(\mathcal L(n,2)\) and let \(b_v\) count the in-neighbors heard by \(v\). Each dyadic threshold \(d\le2n\) supplies a locally marked set \(H_d=\{v:b_v\ge d\}\). Add the out-neighbor set of \(z\) from its one-slot probe to this family \(\mathcal H\). For each \(H\in\mathcal H\), let \(b_{H,j}\) be its tree residual at depth \(j\) and write
\[
  B_{H,j}=n(1+\sqrt{\card H}+j)+f(b_{H,j}).
\]
Interleave the \(O(\log n)\) coverage copies with the density protocol and stop at the first common finish. The resulting bound is
\begin{equation}
\label{eq:threshold-coverage}
 \Ot\!\left(\min\{n^{4/3},(mn)^{3/5},\,\min_{H\in\mathcal H,\ j\ge0} B_{H,j}\}\right).
\end{equation}
The probes and referee election cost \(\Ot(n)\) rounds. The out-neighbor copy supplies the \(\Ot(n)\) cycle bound within the same protocol.

The threshold sets can recover a nonempty set \(H\) separated by an in-degree gap. Suppose all stations outside \(H\) have in-degree at most \(D\ge1\), and all stations in \(H\) have in-degree at least \(4D\). The smallest dyadic \(d>D\) satisfies \(d\le2D\le2n\). The half-reception probe gives \(b_v\le D<d\) outside \(H\) and \(b_v\ge2D\ge d\) within \(H\), so \(H_d=H\). If \(H\cup\In(H)=V\), this yields \(\Ot(n(1+\sqrt{\card H}))\) rounds without supplying the gap or the marks.

\subsection{Propagation Lower Bound with One Mark}
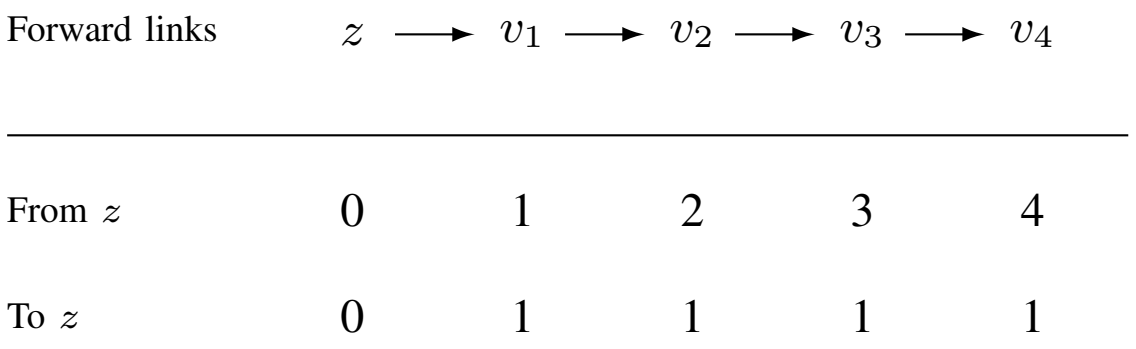
\begin{figure}[!t]
\centering
\setlength{\unitlength}{1pt}
\begin{picture}(226,84)
\put(3,68){\makebox(0,0)[l]{\scriptsize Forward links}}
\put(68,67){\makebox(0,0){\small \(z\)}}
\put(100,67){\makebox(0,0){\small \(v_1\)}}
\put(132,67){\makebox(0,0){\small \(v_2\)}}
\put(164,67){\makebox(0,0){\small \(v_3\)}}
\put(196,67){\makebox(0,0){\small \(v_4\)}}
\put(76,67){\vector(1,0){15}}\put(108,67){\vector(1,0){15}}
\put(140,67){\vector(1,0){15}}\put(172,67){\vector(1,0){15}}
\put(3,48){\line(1,0){211}}
\put(3,34){\makebox(0,0)[l]{\scriptsize From \(z\)}}
\put(3,14){\makebox(0,0)[l]{\scriptsize To \(z\)}}
\put(68,34){\makebox(0,0){\small 0}}\put(100,34){\makebox(0,0){\small 1}}
\put(132,34){\makebox(0,0){\small 2}}\put(164,34){\makebox(0,0){\small 3}}
\put(196,34){\makebox(0,0){\small 4}}
\put(68,14){\makebox(0,0){\small 0}}\put(100,14){\makebox(0,0){\small 1}}
\put(132,14){\makebox(0,0){\small 1}}\put(164,14){\makebox(0,0){\small 1}}
\put(196,14){\makebox(0,0){\small 1}}
\end{picture}
\caption{Directed distances for five stations in Proposition~\ref{prop:latency}. In addition to the forward links drawn, each other station has a direct return arc to \(z\). A bit at \(z\) needs four rounds to reach \(v_4\).}
\label{fig:latency}
\end{figure}

\begin{proposition}[Propagation with a singleton cover]
\label{prop:latency}
For every \(n\ge2\), some strongly connected digraph has one marked receiver with an incoming arc from every other station, and on that digraph gossiping and single-key reporting both need at least \(n-1\) rounds in the worst case.
\end{proposition}
\begin{IEEEproof}
Start with the directed cycle \(z=v_0\to v_1\to\cdots\to v_{n-1}\to z\) and add an arc \(v_i\to z\) from every \(v_i\), \(i>0\), counting duplicates once. Mark \(z\). Each outside station reaches \(z\) in one hop. In the opposite direction the shortest distance from \(z\) to \(v_i\) is \(i\), since every extra arc returns to \(z\) (Fig.~\ref{fig:latency}).

Consider two inputs differing in one bit of \(z\)'s original. For reporting, let \(z\) be the only proposer and vary one bit of its witness. A station's state after \(t\) rounds depends only on inputs at incoming distance at most \(t\), by induction on its observations from in-neighbors. This includes null observations. The required outputs differ at \(v_{n-1}\), so the worst-case time is at least \(n-1\). Theorems~\ref{thm:coverage} and~\ref{thm:sparse} give \(\Ot(n)\) for the respective tasks on these instances.
\end{IEEEproof}

\subsection{Density and Coverage on Two Graph Families}
\label{subsec:separation}
\emph{Dense graphs with a small cover.} Choose \(q=\floor{n^{1/3}}\) centers and a disjoint pool of \(p=\floor{n/2}\) vertices. Direct an arc from each pool vertex to every center. Partition the remaining vertices into \(q\) nearly equal private groups and give each member an arc to its group's center. Add a bidirected clique on \(\floor{n/10}\) pool vertices and a directed Hamiltonian cycle in which each private group is consecutive. The cycle ensures strong connectivity, and the clique gives \(m=\Theta(n^2)\).

During the half-reception probe, each center hears at least \(p/2\) in-neighbors. Every noncenter has in-degree at most \(c=\floor{n/10}+1\). For large \(n\), the smallest dyadic threshold \(d>c\) satisfies \(d\le2c<p/2\), so \(H_d\) is exactly the set of centers. Since every outsider has an arc to a center, the coverage bound is \(\Ot(n\sqrt q)=\Ot(n^{7/6})\). The density bound alone has exponent \(4/3\). Each private vertex has only its cycle predecessor as an in-neighbor. A path from outside its group to the last vertex of the group must traverse the group's \(\Theta(n^{2/3})\) vertices in sequence, giving directed diameter \(\Omega(n^{2/3})\).

\emph{Sparse graphs with many incoming branches.} For integer \(L\ge2\), let \(L^2\) directed cycles of length \(L+1\) share only the minimum-identifier station \(z\). Then \(n=L^3+1\) and \(m=L^2(L+1)=\Theta(n)\). Every simple path from a mark to \(z\) lies within one cycle. If \(\card H<L^2/2\) and \(j<L/2\), more than half the cycles have no marked internal vertex. Each such cycle still has \(L-j\) vertices outside the tree after \(j\) incoming expansions. Consequently \(b_j\ge L^3/4\) and \(f(b_j)=\Theta(n^{4/3})\). If \(\card H\ge L^2/2\) or \(j\ge L/2\), the setup or expansion term is \(\Omega(nL)=\Omega(n^{4/3})\). Thus every choice of marks and depth gives a coverage expression of at least order \(n^{4/3}\), while the density guarantee is \(\Ot(n^{6/5})\).

The two families differ in how many disjoint initial routes are needed to cover the graph. In the dense example, thresholding can name few receivers whose predecessor sets together include every outsider. In the sparse example, a path from an internal mark supplies no vertices in the other cycles. Decreasing the residual then requires either naming marks in many cycles or expanding the incoming radius by a number of layers proportional to their length. This comparison concerns the guarantees in~\eqref{eq:density} and~\eqref{eq:coverage}, and is independent of the lower bound in Proposition~\ref{prop:latency}.

\section{Discussion and Conclusion}
\label{sec:discussion}
\subsection{Interpreting the Coverage Bound}
For a target exponent \(\theta\in[1,4/3]\), the expression inside the minimum of Theorem~\ref{thm:coverage} is \(O(n^\theta)\) at a depth \(j\) precisely when
\begin{equation}
\label{eq:target-exponent}
\begin{aligned}
\card H &= O(n^{2\theta-2}), & j &= O(n^{\theta-1}),\\
b_j &= O(n^{3\theta/2-1}). &&
\end{aligned}
\end{equation}
The first two inequalities follow from the costs of reporting and expanding. The residual term is \(b_j^2\) for \(b_j\le\sqrt n\), which is then at most \(n\). For \(b_j>\sqrt n\), it is \((nb_j)^{2/3}\), so comparing it to \(n^\theta\) gives the third inequality. This identifies how a larger marked set can trade against a smaller depth or residual. Table~\ref{tab:coverage-targets} lists the exponents for representative targets.

\begin{table}[!t]
\caption{Exponent Thresholds for a Coverage Budget}
\label{tab:coverage-targets}
\centering
\renewcommand{\arraystretch}{1.17}
\begin{tabular}{@{}cccc@{}}
\toprule
Target \(\theta\) & Marks \(\card H\) & Depth \(j\) & Residual \(b_j\) \\
\midrule
\(1\) & \(0\) & \(0\) & \(1/2\) \\
\(7/6\) & \(1/3\) & \(1/6\) & \(3/4\) \\
\(6/5\) & \(2/5\) & \(1/5\) & \(4/5\) \\
\(4/3\) & \(2/3\) & \(1/3\) & \(1\) \\
\bottomrule
\end{tabular}
\end{table}

The thresholds apply to the residual of the recovered tree. Estimates based only on \(\card{H\cup\{z\}}\) may miss a favorable instance, as on the directed cycle of Fig.~\ref{fig:witness-cycle}. Conversely, a low residual at a large depth need not be useful if the layer budget already exceeds the target. The stopping rule accounts for both terms with only current information. On a graph with \(m=\Theta(n^c)\), setting \(\theta=\min\{4/3,3(1+c)/5\}\) compares the structural budget with the density exponent on the same graph. For any fixed \(0<\varepsilon<1/3\), substituting \(\theta=4/3-\varepsilon\) in~\eqref{eq:target-exponent} gives explicit conditions for a sub-\(4/3\) bound.

\subsection{Packet Size and Local Computation}
The bounds count rounds and use unrestricted aggregation. A saved schedule requires one action bit per station per recorded round. A simple route uses at most \(n-1\) arcs, so the route metadata for \(q\) distinct marked reports requires at most \(O(qn\log N)\) bits at the referee. The schedule search is finite and deterministic, and it can require substantial local computation. These resources are outside the round metric. An implementation with explicit, efficiently generated selectors could retain the same control flow where those selectors supply the required isolation bounds.

In a density trial, a phase inventory contains at most \(n\) owner tags, each of \(O(\log N)\) bits. A feedback report contains one sender list and one union of tag inventories. Its \(O(n\log N)\) bits suffice both to retire named senders and to publish their tags. A replay packet may aggregate up to \(n\) such reports and therefore use \(O(n^2\log N)\) control bits. The replay that delivers the original records may also aggregate their input payloads.

The effect of a packet cap can be seen even at one receiver. Suppose originals have \(D_{\rm bit}\) bits each and a packet carries at most \(P_{\rm bit}\) bits, including any identifier. Fix one station's own input and vary the other \(n-1\). The station must distinguish \(2^{(n-1)D_{\rm bit}}\) possible outputs. With silence indistinguishable from collision, one round produces at most \(2^{P_{\rm bit}+1}\) different observations, counting all allowable packet lengths and the null observation. The station's own actions are determined by its past observations and its fixed input. Thus any deterministic bounded-packet variant needs at least \((n-1)D_{\rm bit}/(P_{\rm bit}+1)\) rounds in the worst case, even on a complete digraph.

For positive-length originals, the same variant also needs at least the directed diameter in rounds. Apply the causality argument of Proposition~\ref{prop:latency} to a pair attaining that diameter. Computing a compact function of all inputs can avoid the output-size term. For example, Chang and Guan~\cite{changguan} give a near-linear randomized round bound for aggregation with \(O(\log n)\)-bit packets in undirected networks, with an energy bound tied to the minimum maximum degree of a spanning tree.

\subsection{Conclusion}
Recorded transmission decisions let multiple receivers publish their local acknowledgments in parallel. This removes the identifier-range scan from density-sensitive deterministic gossiping. Sparse reporting reaches a different scaling regime by replicating pending keys before electing inventories. Report paths then supply a gathering tree whose coverage can be measured during execution. The two gossiping protocols give different gains on the graph families in Section~\ref{subsec:separation}. Obtaining a worst-case exponent below \(4/3\) on all strongly connected digraphs remains an open direction.

\section*{Acknowledgment}
\mbox{OpenAI's ChatGPT} assisted with editing and proof review. The author developed the core ideas and algorithms.

\begin{IEEEbiographynophoto}{Qin Xin}
received the Ph.D. degree in computer science from the University of Liverpool, Liverpool, U.K. He is a Professor of Computer Science with the Faculty of Science and Technology, University of the Faroe Islands, T\'orshavn, Faroe Islands. His research interests include the design and analysis of distributed and parallel algorithms, wireless communication, and combinatorial optimization.
\end{IEEEbiographynophoto}
\end{document}